\documentclass[aps,prd,reprint,nofootinbib,floatfix]{revtex4-2}

\usepackage{tikz}
\usetikzlibrary{positioning,arrows.meta,calc}
\usepackage{amsmath,amssymb,graphicx,booktabs}
\usepackage[hidelinks]{hyperref}
\newcommand{\norm}[1]{\lVert #1\rVert_2}

\begin{document}
\title{Testing Heavy-Neutrino Multiplicity with Grouped Flavour Strengths in the Type-I Seesaw}
\author{Kainat Qamar}
\email{kainatqamar@estudiantes.fisica.unam.mx}
\affiliation{Instituto de F\'{i}sica, Universidad Nacional Aut\'{o}noma de M\'{e}xico, Ciudad de M\'{e}xico, C.P. 04510, Mexico}
\date{\today}

\begin{abstract}
We investigate heavy-neutrino multiplicity in the type-I seesaw using flavour measurements that need not resolve every heavy state. From the exact Takagi mass-block identity, we derive phase-independent singular-value bounds and express them as necessary conditions on the mass-weighted flavour strengths of two disjoint groups.
For the canonical tree-level seesaw with at most three singlets, the strongest pairwise and combined three-flavour certificates satisfy $B_{\rm pair}\leq m_3$ and $B_{3f}\leq m_3+m_1$, respectively, with $m_1$ and $m_3$ the smallest and largest light-neutrino masses.
These bounds allow unequal heavy masses and flavour-independent state weights; a separate product bound applies to two singlets.
Four-singlet seesaw solutions demonstrate that the combined bound can be violated even when all pairwise bounds are satisfied.
We extend the analysis to bounded reconstruction uncertainties, additive contamination and constant effective active-sector mass corrections.
A local scan of 12\,000 leading-order configurations, high-precision diagonalization of selected benchmarks and finite one-loop active-block checks illustrate the test. Inclusive production estimates also show the experimental limitations of the combined-only benchmarks considered here.
\end{abstract}
\maketitle
\section{Introduction}
In the type-I seesaw, sterile Majorana fermions generate the light-neutrino masses. Cancellations between their contributions can accommodate sizable active-heavy mixing despite the small light masses; the rank structure of these cancellations was investigated in Ref.~\cite{kersten}.
The number of sterile states participating in the seesaw is therefore an important question for the interpretation of heavy-neutral-lepton searches.
Studies of flavour composition and realistic search benchmarks include Refs.~\cite{minimal,hnlbench}, while Refs.~\cite{global,globalnew} address global constraints on heavy-neutrino mixing and leptonic nonunitarity.
Matrix inequalities for seesaw spectra and mixing \cite{flieger} and singular-value analyses of nonunitarity \cite{bielas,porwit} provide related approaches to the multiplicity question.

Reference~\cite{drewes} relates flavour alignment and mass-weighted mixings to sterile-sector multiplicity. In particular, its strength-minor diagnostics in Eqs.~(23)--(25) test departures from factorisation and can indicate multiplicities beyond three.
It also discusses summed flavour mixings for unresolved states, although individual-state reconstruction assumes kinematically distinguishable heavy neutrinos.
Here we ask a different question: what necessary conditions on the absolute strengths of two disjoint groups follow from the exact mass-block identity if individual states within a group cannot be resolved?

We obtain finite-mass thresholds for certificates constructed from the square roots of the grouped strengths, allowing unequal masses and flavour-independent weights.
A key result is that a four-singlet configuration can violate the combined three-flavour bound for the canonical at-most-three-singlet seesaw while satisfying its three pairwise bounds.
Our contribution is the finite-mass threshold for these grouped observables and its extension to bounded uncertainties and effective mass corrections. The connection between flavour misalignment and multiplicity is established in earlier work.
Violation of a necessary bound rules out the assumed restricted model, but satisfying it does not prove compatibility.

We first derive the singular-value inequalities and grouped-strength bounds, then examine their robustness, radiative extensions and numerical realization. Detailed proofs and numerical methods are given in the Appendices.

\section{Theoretical framework}
Consider three active neutrinos and $n$ additional sterile Majorana neutrinos, with no other neutral fermions contributing to the mass matrix.
In the charged-lepton mass basis and a left-handed neutral-fermion basis, choose the symmetric mass matrix and Takagi convention
\begin{equation}
\begin{gathered}
\mathcal M=\begin{pmatrix}\Delta_{LL}&m_D\\m_D^T&M_R\end{pmatrix},
\qquad U=\begin{pmatrix}K&S\\T_s&V\end{pmatrix},\\
U^T\mathcal M U=\operatorname{diag}(D_\ell,D_H).
\end{gathered}
\end{equation}
Here $\Delta_{LL}$ is a symmetric $3\times3$ matrix, $m_D$ is $3\times n$, and $M_R$ is symmetric and $n\times n$. The full mixing matrix $U$ is unitary, with $K$ of dimension $3\times3$ and $S$ of dimension $3\times n$; $T_s$ and $V$ have dimensions $n\times3$ and $n\times n$, respectively.
The diagonal matrices are $D_\ell=\operatorname{diag}(m_1,m_2,m_3)$ and $D_H=\operatorname{diag}(M_1,\ldots,M_n)$, with $M_I$ denoting the physical heavy masses in this mass-matrix prescription.
The diagonal masses are nonnegative, with positive heavy masses. Throughout, $m_1\le m_2\le m_3$ are ordered by mass, rather than by the conventional oscillation labels for inverted ordering. Unitarity implies $KK^\dagger+SS^\dagger=I_3$ and $\norm K\le1$. With $Q=S\sqrt{D_H}$ the exact identity is
\begin{equation}\label{identity}
QQ^T=\Delta_{LL}^*-KD_\ell K^T.
\end{equation}
The canonical tree-level model has $\Delta_{LL}=0$. Writing $\epsilon=\norm{\Delta_{LL}}$, singular-value contraction and perturbation imply $t_j\le m_{4-j}+\epsilon$ for $t_j=\sigma_j(QQ^T)$, ordered decreasingly. The identity applies to a common constant mass matrix; separately defined pole residues need not obey it.
\section{Exact multiplicity theorems}
Let $s_j=\sigma_j(Q)$, padding with zeros as necessary. For two singlets use a reduced SVD $Q=L\Sigma W^\dagger$. The nonzero singular values of $QQ^T$ equal those of $\Sigma C\Sigma$, where $C=W^\dagger W^*$ is unitary. Taking determinants gives $s_1s_2=\sqrt{t_1t_2}$, including rank-deficient cases. Thus at tree level $s_1s_2\le\sqrt{m_2m_3}$. The two-singlet tree-level spectrum also has a massless light state.

For three singlets, use the square SVD with the same definition of $C$ and let $E$ be the span of the first two coordinate vectors. Since $\dim(E\cap C^{-1}E)\ge1$, choose nonzero $y$ in this intersection. For $s_2>0$, take $x=\Sigma_E^{-1}y$ in $E$. Then $\|x\|\le\|y\|/s_2$ and $\|\Sigma C\Sigma x\|\ge s_2\|y\|$. Therefore $s_2^2\le t_1$; the zero case is trivial. For a square $Q$, minimum singular-value supermultiplicativity gives $s_3^2\le t_3$ (for fewer columns $s_3=0$). Padding $Q$ with zero columns extends the three-singlet proof to $n<3$ without changing $QQ^T$ or the nonzero singular values. Hence, for $n\leq3$,
\begin{equation}
\begin{aligned}
s_2^2 &\le m_3+\epsilon,\\
s_2^2+s_3^2 &\le m_3+m_1+2\epsilon.
\end{aligned}
\end{equation}
The dimensional argument no longer holds for four columns: $Q=((a,ia,0,0),(0,0,b,ib),(0,0,0,0))$ in row notation gives $QQ^T=0$ but $s_2^2=2\min(a^2,b^2)$ for positive real $a,b$. This algebraic counterexample does not represent a fitted spectrum.
\section{Grouped flavour observables}
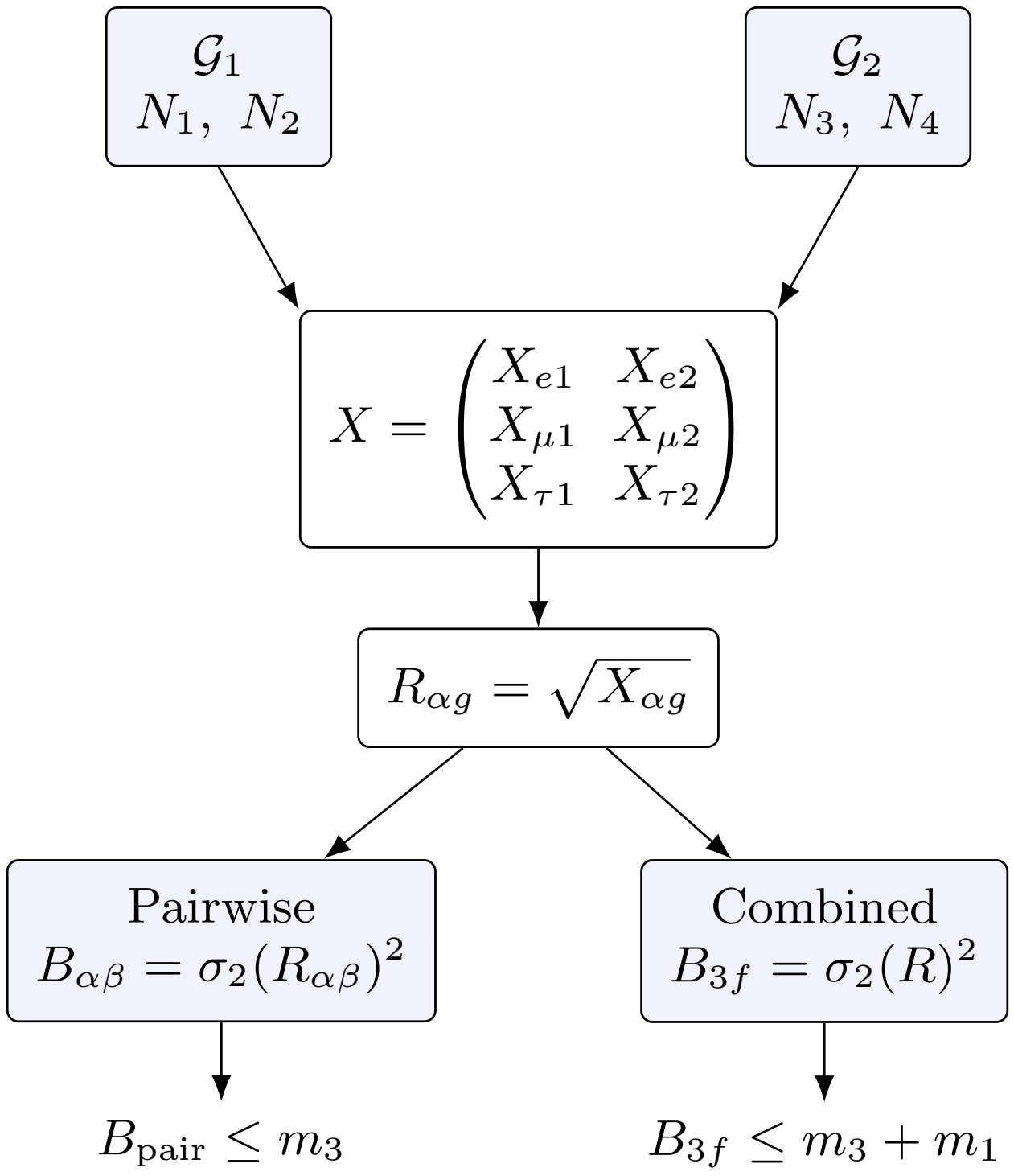
\begin{figure}[htbp]
\centering
\resizebox{.98\linewidth}{!}{%
\begin{tikzpicture}[
    font=\small,
    >=Latex,
    node distance=5mm,
    every node/.style={align=center},
    stage/.style={draw,rounded corners=2pt,inner sep=5pt}
]

\node[stage,fill=blue!5] (g1)
    {$\mathcal G_1$\\ $N_1,\ N_2$};

\node[stage,fill=blue!5,right=26mm of g1] (g2)
    {$\mathcal G_2$\\ $N_3,\ N_4$};

\coordinate (mid) at ($(g1.south)!0.5!(g2.south)$);

\node[stage,below=9mm of mid] (x)
    {$X=\begin{pmatrix}
    X_{e1}&X_{e2}\\
    X_{\mu1}&X_{\mu2}\\
    X_{\tau1}&X_{\tau2}
    \end{pmatrix}$};

\draw[->] (g1.south) -- (x.north west);
\draw[->] (g2.south) -- (x.north east);

\node[stage,below=of x] (r)
    {$R_{\alpha g}=\sqrt{X_{\alpha g}}$};

\draw[->] (x) -- (r);

\node[stage,below left=7mm and -5mm of r,
      fill=blue!5] (p)
    {Pairwise\\
    $B_{\alpha\beta}=\sigma_2(R_{\alpha\beta})^2$};

\node[stage,below right=7mm and -5mm of r,
      fill=blue!5] (c)
    {Combined\\
    $B_{3f}=\sigma_2(R)^2$};

\draw[->] (r) -- (p);
\draw[->] (r) -- (c);

\node[below=5mm of p] (pb)
    {$B_{\rm pair}\le m_3$};

\node[below=5mm of c] (cb)
    {$B_{3f}\le m_3+m_1$};

\draw[->] (p) -- (pb);
\draw[->] (c) -- (cb);

\end{tikzpicture}
}

\caption{Construction of the pairwise and combined certificates for an example with two groups of heavy states. The inequalities at the bottom apply to the canonical tree-level hypothesis $n\leq 3$.}
\label{fig:concept}
\end{figure}

For two disjoint groups of heavy mass eigenstates $\mathcal G_g$, $g=1,2$, and charged-lepton flavours $\alpha=e,\mu,\tau$, define
\begin{equation}
\begin{aligned}
X_{\alpha g}&=\sum_{I\in\mathcal G_g}p_I M_I|S_{\alpha I}|^2,\\
R_{\alpha g}&=\sqrt{X_{\alpha g}},
\end{aligned}
\end{equation}
with flavour-independent $0\le p_I\le1$. Unobserved columns have zero weight. Both $X$ and the certificates have mass dimension one, whereas $R$ has mass dimension one half. Let $R_{\alpha\beta}$ be the $2\times2$ submatrix obtained by retaining rows $\alpha$ and $\beta$ of the $3\times2$ matrix $R$. Define $B_{\alpha\beta}=\sigma_2(R_{\alpha\beta})^2$, $B_{\rm pair}=\max_{\alpha<\beta}B_{\alpha\beta}$ and $B_{3f}=\sigma_2(R)^2$.
Figure~\ref{fig:concept} summarizes the construction for an illustrative four-state grouping.

Let $A=Q\sqrt P$, where $P=\operatorname{diag}(p_1,\ldots,p_n)$ includes zero weights for states outside the two groups. The two-row Gram matrix of $A$ has diagonal entries $E=\sum_gX_{\alpha g}$ and $F=\sum_gX_{\beta g}$ and off-diagonal $z$. Cauchy--Schwarz gives $|z|\le C=\sum_g\sqrt{X_{\alpha g}X_{\beta g}}$. The Gram matrix of $R_{\alpha\beta}$ has the same diagonal and off-diagonal $C$. Its smaller eigenvalue is
\begin{equation}
\begin{aligned}
B_{\alpha\beta}&=\frac{E+F-\sqrt{(E-F)^2+4C^2}}{2}\\
&\le\sigma_2(A_{\alpha\beta})^2\le s_2^2.
\end{aligned}
\end{equation}
For all three flavours, let $Q_1$ be the best rank-one Frobenius approximation and $A_1=Q_1\sqrt P$. Grouped row norms map $A_1$ to a rank-at-most-one matrix $R_1$. The reverse triangle inequality and disjointness give $\|R-R_1\|_F^2\le\|A-A_1\|_F^2\le s_2^2+s_3^2$. Eckart--Young therefore gives $B_{3f}\le s_2^2+s_3^2$.

For two singlets with both groups nonempty, each group is a singleton. The absolute value of each two-row minor of $R=|A|$ is bounded by that of the corresponding minor of $A$ by the reverse triangle inequality. Cauchy--Binet and contraction give $\sigma_1(R)\sigma_2(R)\le s_1s_2$. Empty groups give zero.

\paragraph{Grouped-strength consistency conditions.}
For the canonical tree-level type-I seesaw, the grouped strengths defined above necessarily satisfy
\begin{align}
\boxed{\sigma_1(R)\sigma_2(R)\leq\sqrt{m_2m_3}}\quad &(n=2),\label{eq:two-product}\\
\boxed{B_{\rm pair}\leq m_3}\qquad &(n\leq3),\label{eq:pair-bound}\\
\boxed{B_{3f}\leq m_3+m_1}\qquad &(n\leq3).\label{eq:combined-bound}
\end{align}
The bounds hold for arbitrary mixing phases, unequal positive heavy masses and admissible flavour-independent weights. Violation of either Eq.~\eqref{eq:pair-bound} or Eq.~\eqref{eq:combined-bound} excludes $n\leq3$, provided the assumed mass model and reconstruction of the grouped strengths are valid.
If only a group's lower mass limit $\underline M_g>0$ and its absolute non-mass-weighted strengths $Y_{\alpha g}=\sum_{I\in\mathcal G_g}p_I|S_{\alpha I}|^2$ are available, define
\begin{equation}\label{lowergroup}
X_{\alpha g}^{\rm low}=\underline M_g Y_{\alpha g},\qquad \underline M_g\le M_I\ (I\in\mathcal G_g).
\end{equation}
These are admissible grouped strengths with effective weights $p'_I=p_I\underline M_g/M_I\in[0,1]$. Thus the three bounds apply to $X^{\rm low}$ without resolving the individual masses, provided $Y$ and the mass limits are correctly reconstructed. The argument uses admissible weights rather than entrywise monotonicity of the certificates.

For $T_X=\sum_{\alpha g}X_{\alpha g}$ and $P_X=\sum_{\alpha<\beta}(R_{\alpha1}R_{\beta2}-R_{\alpha2}R_{\beta1})^2$, Cauchy--Binet gives
\begin{equation} B_{3f}=\frac{T_X-\sqrt{T_X^2-4P_X}}{2}.\end{equation}
For a nonnegative cap $L$, exclusion is equivalent to $T_X>2L$ and $P_X>L(T_X-L)$. The combined certificate aggregates amplitude minors of the same six strengths. Its advantage over the separate pairwise bounds should not be taken to imply an advantage over every possible joint test.
\section{Robustness against uncertainties}
For a simultaneous allowed region $\mathcal C$ of strengths define $B_{\rm rob}=\inf_{X\in\mathcal C}B(X)$. A conservative rejection requires this infimum to exceed the largest allowed theoretical cap. For amplitude error $\norm{\widehat R-R}\le\rho$, singular-value perturbation yields
\begin{equation}B(R)\ge[\max(0,\sqrt{B(\widehat R)}-\rho)]^2.\end{equation}
For independent strength intervals, write amplitude endpoints $\ell_{\alpha g},h_{\alpha g}$. A minimizing right singular vector can be chosen as $(\cos\theta,-\sin\theta)$ since $R$ is nonnegative. Interchanging the two compact minimizations gives the exact expression
\begin{align}B_{\rm box}&=\min_{0\le\theta\le\pi/2}\sum_\alpha\max(0,d^-_\alpha,-d^+_\alpha)^2,\\d^-_\alpha&=\ell_{\alpha1}\cos\theta-h_{\alpha2}\sin\theta,\\d^+_\alpha&=h_{\alpha1}\cos\theta-\ell_{\alpha2}\sin\theta.\end{align}
Partition at the zeros of these differences. On each piece the objective is $A\cos^2\theta+B\sin^2\theta-2C\sin\theta\cos\theta$; evaluate endpoints and stationary points. The minimization is exact for a rectangular uncertainty region.
To test persistence of the combined-only pattern, the largest pairwise certificate over the same box is also needed. For a pair of rows, let $R_+=\left(\begin{smallmatrix}h_{\alpha1}&\ell_{\alpha2}\\\ell_{\beta1}&h_{\beta2}\end{smallmatrix}\right)$ and $R_-=\left(\begin{smallmatrix}\ell_{\alpha1}&h_{\alpha2}\\h_{\beta1}&\ell_{\beta2}\end{smallmatrix}\right)$. Then
\begin{equation}\label{eq:pairboxmax}
B_{\rm pair}^{\max}=\max_{\alpha<\beta,\,\pm}\sigma_2^2(R_\pm).
\end{equation}
The checkerboard corners follow from the derivative signs of the smaller singular value for a nonnegative $2\times2$ matrix (Appendix~\ref{app:pairmax}). Consequently $B_{\rm box}>m_3+m_1$ and $B_{\rm pair}^{\max}<m_3$ ensure the combined-only pattern throughout the box at a fixed tree-level null spectrum. Satisfying the separate pairwise bounds alone does not establish compatibility with the null.

For nonnegative additive contamination $D$ with $X_{\rm obs}=X+D$ and $\sum D_{\alpha g}\le T$, the entrywise square-root difference has squared Frobenius norm at most $T$. Thus $B(X)\ge[\max(0,\sqrt{B(X_{\rm obs})}-\sqrt T-\rho)]^2$ with a separate amplitude error $\rho$ applied to the contaminated amplitude. The amplitude error and contamination budgets must not count the same uncertainty twice. For Poisson counts, simultaneous Garwood intervals \cite{garwood} can be constructed using Bonferroni allocation and propagated through a justified detector model. If the resulting region has joint coverage $1-\alpha$, rejecting only when it lies entirely outside the null region controls false rejection at $\alpha$. Theoretical nuisance coverage must also be included.
\section{Radiative corrections}
Equation~\eqref{identity} gives the corrected caps $m_3+\epsilon$, $m_3+m_1+2\epsilon$, and $\sqrt{(m_2+\epsilon)(m_3+\epsilon)}$ for the pairwise, combined and two-singlet product tests, respectively. For a general diagonal radiative reweighting in the positive diagonal sterile basis, define $q=m_D M_R^{-1/2}$, distinct from the exact physical $Q$, and suppose that the leading corrected light matrix has the form $-q\operatorname{diag}(w_I)q^T$. Finite electroweak corrections motivate such a representation \cite{loop,lopez}. We follow the column-retuning approach discussed in Ref.~\cite{miele} to examine the grouped certificates under a finite active-block prescription. The algebraic extension assumes the given mass representation, independent of a particular loop normalization; it does not imply matching to pole quantities. For positive weights, replacing $q$ by $q\operatorname{diag}(w_I^{-1/2})$ restores the original leading-order mass relation. Such retuning alone does not establish technical naturalness. Nor does a correction norm for a four-singlet construction bound the three-singlet hypothesis.
Within the leading-order prescription define $q_w=q\operatorname{diag}(\sqrt{w_I})$, allowing complex square roots. If the physical light matrix is represented by $-q_wq_w^T+E$ with $\norm E\le\epsilon_{\rm rem}$, the preceding proofs apply to strengths $\widetilde X_{\alpha g}=\sum_{I\in\mathcal G_g}p_I|w_I||q_{\alpha I}|^2$. In particular,
\begin{equation}\label{weighted} B_{3f}(\widetilde X)\le m_3+m_1+2\epsilon_{\rm rem}\quad(n\le3).\end{equation}
If $|w_I|\ge\omega_g>0$ throughout group $g$, the same bound holds for $X^{\rm low}_{\alpha g}=\omega_g\sum_{I\in\mathcal G_g}p_I|q_{\alpha I}|^2$, by using weights $p_I\omega_g/|w_I|\le1$ in the grouped theorem. As in Eq.~\eqref{lowergroup}, admissible weighting avoids any assumption of entrywise monotonicity. Applying the bound to data requires a justified remainder budget and matching of $q$ to measured pole amplitudes under the null hypothesis.

\subsection{Finite electroweak active-block prescription}
For the numerical checks below, specialize to the finite neutral-boson contribution to the active Majorana block of the type-I seesaw with one SM Higgs doublet \cite{loop,lopez}. With $v=246$ GeV, $m_Z=91.1876$ GeV and $m_h=125.1$ GeV, define the dimensionless function
\begin{equation}\label{eq:loopweight}
\begin{split}
 f(d)={}&\frac{d^2}{16\pi^2v^2}
 \left[3\frac{\ln(d^2/m_Z^2)}{d^2/m_Z^2-1}\right.\\
 &\left.+\frac{\ln(d^2/m_h^2)}{d^2/m_h^2-1}\right].
\end{split}
\end{equation}
The limiting values at zero and at the boson thresholds are understood by continuity. Let $d_a^{(0)}$ be all tree-level Takagi masses and let $L^{(0)}=(K^{(0)}\; S^{(0)})$. In the convention of Eq.~\eqref{identity}, the finite zero-momentum correction is
\begin{equation}\label{eq:loopblock}
 \Delta_{LL}^{(1)}=L^{(0)*}
 \operatorname{diag}\!\left(d_a^{(0)} f(d_a^{(0)})\right)
 L^{(0)\dagger}.
\end{equation}
The leading seesaw expansion gives $\Delta_{LL}^{(1)}\simeq q\operatorname{diag}(f(r_I))q^T$, with $r_I=(M_R)_{II}$ the positive sterile input masses. Thus $w_I=1-f(r_I)$ in the leading light-mass relation. For the chosen benchmarks the weights are positive.

For each retuned example set $q'=q\operatorname{diag}((1-f(r_I))^{-1/2})$, evaluate Eq.~\eqref{eq:loopblock} on its tree spectrum, insert the resulting block once, and diagonalize the full matrix using 75-digit arithmetic. The prescription uses all exact tree eigenstates but holds the active correction fixed. It omits corrections to other blocks, wave-function factors, momentum-dependent pole effects and higher orders.
\section{Numerical phenomenology}
\begin{figure}[htbp]\centering\includegraphics[width=.95\linewidth]{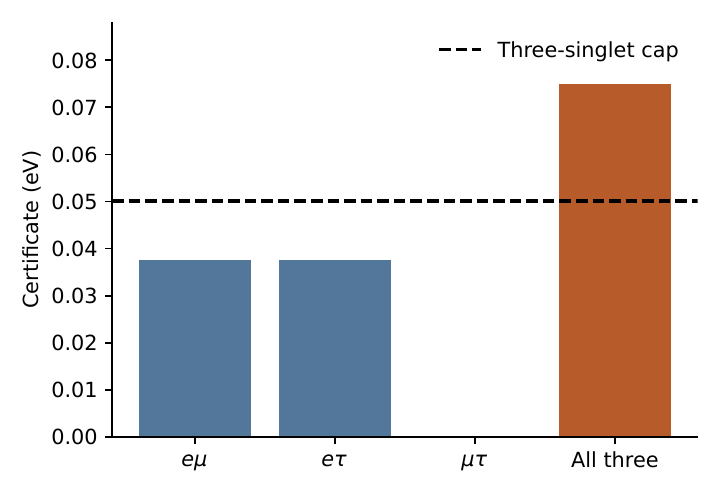}\caption{Algebraic illustration: only the combined certificate exceeds the cap.}\label{fig:adv}\end{figure}

Consider the algebraic strength matrix $X=((0.075,0),(0,0.0375),(0,0.0375))$ eV in row notation. The pairwise certificates are $0.0375,0.0375,0$ eV while $B_{3f}=0.075$ eV. For $m_1=0$, $m_3=0.05010988$ eV, only the combined test violates the cap. Figure~\ref{fig:adv} illustrates this algebraic example, which is not a physical model fit. Its cap differs slightly from the target mass used for the seesaw solutions below.

\begin{figure}[htbp]\centering\includegraphics[width=.95\linewidth]{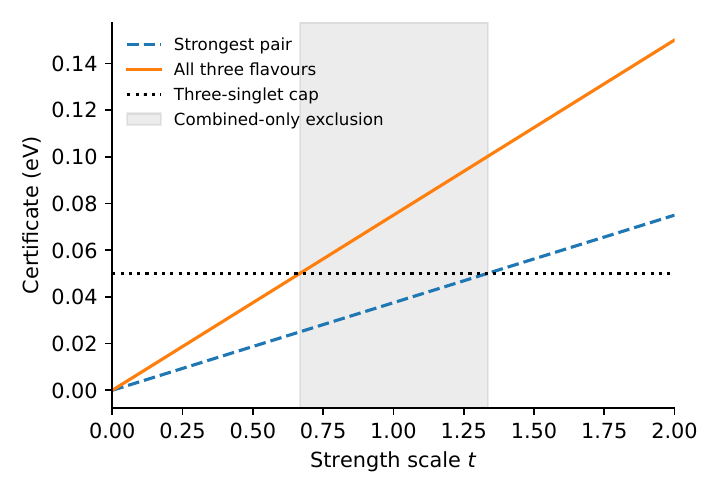}\caption{Scaling of the strongest pair and combined certificates for the algebraic example.}\label{fig:scale}\end{figure}

Under uniform strength scaling $X(t)=tX_0$ with $t\ge0$, all certificates scale linearly. For the algebraic example, the combined-only exclusion region is $0.66813173<t\le1.33626347$ (Fig.~\ref{fig:scale}).
For independent relative strength intervals of half-width $\delta\in[0,1]$ around the algebraic example, the zero entries remain zero. The columns retain disjoint support, so their squared norms are the eigenvalues of $R^TR$. Both can attain their lower endpoints simultaneously. Hence $B_{\rm box}=0.075(1-\delta)$ eV, with guaranteed combined exclusion for $\delta<0.33186827$. This threshold relies on the special zero-entry structure of the example. The corresponding calculation for the nonzero strengths of the seesaw benchmarks is shown in Fig.~\ref{fig:rob}.
\subsection{Explicit four-singlet constructions}
We use representative normal-ordering target masses $(0,0.00868,0.05011)$ eV, squared mixing-angle sines $\sin^2\theta_{12}=0.307$, $\sin^2\theta_{13}=0.022$, and $\sin^2\theta_{23}=0.550$, with all CP phases set to zero.
These are representative inputs rather than the global best-fit values (see Ref.~\cite{nufit} for oscillation-fit results).
The sterile input masses in GeV are 10, 10.001, 20, and 20.001.
The benchmark grouping is $\mathcal G_1=\{1,2\}$ and $\mathcal G_2=\{3,4\}$, with $p_I=1$ for all four states; the exact certificates use the diagonalized masses and mixings.

Let $D_\ell^{\rm tar}$ denote the diagonal matrix of target light masses and $U_\nu$ the corresponding unitary light-neutrino mixing matrix.
Starting from $q_0=iU_\nu^*\sqrt{D_\ell^{\rm tar}}(I_3\;0)$, complex orthogonal transformations (as in the Casas--Ibarra construction \cite{ci}) preserve $qq^T$.
The local scan starts from an optimized four-singlet seed $q_{\rm seed}$ satisfying the same leading-order mass relation. We construct each trial as
\begin{equation}
q=q_{\rm seed}\exp(\Omega),\qquad \Omega^T=-\Omega.
\label{eq:scantrial}
\end{equation}
The independent upper-triangular entries of the complex $4\times4$ generator $\Omega$ are $a+ib$ with $a$ and $b$ independently drawn from normal distributions of zero mean and standard deviation equal to the prescribed perturbation scale.
The lower-triangular entries follow by antisymmetry and the diagonal entries vanish.
We generate 1500 trials at each of eight scales (0.01, 0.03, 0.1, 0.3, 0.6, 1, 1.5, 2), using pseudorandom seed 283.

At leading order the grouped strengths are computed from $|q_{\alpha I}|^2$.
The light-mass residual is defined by
\begin{equation}
r_m=\big\|-qq^T-U_\nu^*D_\ell^{\rm tar}U_\nu^\dagger\big\|_F.
\label{eq:massresidual}
\end{equation}
Since $U_\nu$ is real for the chosen inputs, this is equivalent to the expression using $U_\nu D_\ell^{\rm tar}U_\nu^T$ in the numerical scan.
Of 12\,000 trials, 3261 satisfy the strict leading-order combined-only inequalities and the residual cut $r_m<10^{-8}$ eV; the largest residual among accepted trials is $3.31\times10^{-11}$ eV.
The acceptance fraction describes this local sample and depends on the seed and perturbation scales. All plotted trials are generated from the seesaw mass relation; separate generic-matrix and interval tests are algebraic cross-checks.

Three selected matrices are diagonalized using a 65-digit real symmetric representation of the Takagi problem for the full seven-dimensional mass matrix. Their light masses agree with the targets within $4.2\times10^{-7}$ eV; the maximum deviation of the magnitudes of the light mixing elements from those of $U_\nu$ is $3.4\times10^{-6}$.
\begin{table}[htbp]\caption{Selected exact tree-level benchmarks. Certificates are in eV.}\label{tab:treebench}\begin{ruledtabular}\small\setlength{\tabcolsep}{3pt}\begin{tabular}{lrrr}Point&$U_{\rm tot}^2$&$B_{\rm pair}$&$B_{3f}$\\\hline Original&$2.688652\times10^{-10}$&0.038869&0.061351\\High mixing&$8.848752\times10^{-6}$&0.037663&0.051640\\Best margin&$2.717642\times10^{-10}$&0.038342&0.062291\end{tabular}\end{ruledtabular}\end{table}
In all three exact tree-level benchmarks of Table~\ref{tab:treebench}, the combined certificate exceeds the cap near 0.05011 eV, whereas the three pairwise certificates remain below it. At a fixed tree-level null cap, the Frobenius amplitude bound guarantees combined violation for relative entrywise strength uncertainties below 2.329\%, 0.002004\%, and 2.408\%, respectively. These sufficient thresholds concern combined violation alone; we calculate the exact joint condition with pairwise nonviolation below.
We compute the total mixing as $U_{\rm tot}^2=\sum_{\alpha,I}|S_{\alpha I}|^2$ directly from the Takagi matrix.

The numerical reproduction archive documents the selected matrices and validation scripts. Validation comprises mass-relation reconstruction, high-precision Takagi and unitarity checks, and independent calculations of the certificates and uncertainty extrema. The numerical plots come from these calculations.
For fixed measured strengths, the combined null cap depends on the lightest mass $m_0$. For normal ordering at the representative splitting $\Delta=m_3^2-m_1^2=(0.05011~\mathrm{eV})^2$, it is $L(m_0)=m_0+\sqrt{m_0^2+\Delta}$. A fixed certificate $B_{3f}>\sqrt\Delta$ violates the combined tree-level null bound only for
\begin{equation}
m_0<\frac{B_{3f}^2-\Delta}{2B_{3f}}.
\end{equation}
The thresholds for the original, high-mixing and best-margin certificates are respectively $10.21$, $1.51$ and $10.99$ meV, with their pairwise bounds still satisfied. These thresholds vary only the null cap, leaving the strengths and splitting fixed. They do not correspond to new seesaw fits at nonzero $m_0$. An exclusion must use the largest cap allowed by the independently constrained light spectrum and the correction budget, rather than treating the benchmark choice $m_0=0$ as a measurement.

\begin{figure}[htbp]\centering\includegraphics[width=.98\linewidth]{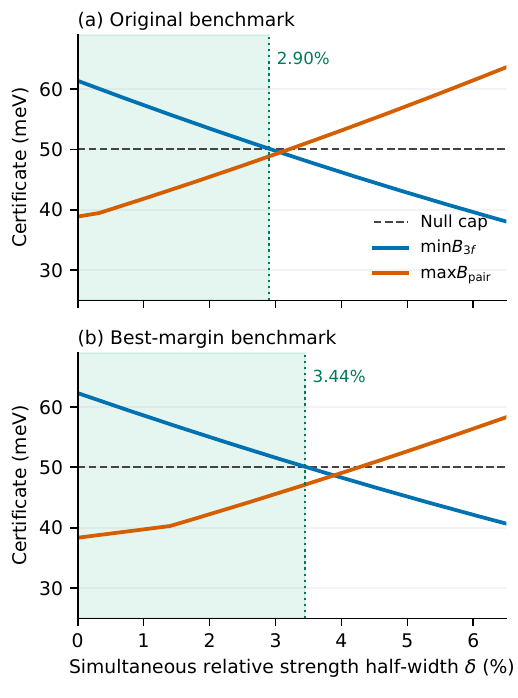}\caption{Exact strength-box extrema for two four-singlet tree-level benchmarks with nonzero central strengths. The dashed line marks the fixed null cap $50.11$ meV. The shaded region preserves combined-only violation throughout the box, up to the boundary marked by the dotted line.}\label{fig:rob}\end{figure}

\paragraph{Exact interval robustness of the numerical benchmarks.}
Using $X_{\alpha g}^{(0)}$ obtained from the full tree-level Takagi matrices, allow each of the six strengths independently to lie in
\begin{equation}
(1-\delta)X_{\alpha g}^{(0)}\le X_{\alpha g}\le
(1+\delta)X_{\alpha g}^{(0)} .
\end{equation}
For a common fixed representative null cap of $0.05011$ eV, the exact lower combined certificate and upper pairwise certificate cross the cap at relative half-widths $(2.9003,3.2338)\%$ (original), $(0.002218,0.018519)\%$ (high mixing) and $(3.4442,4.2966)\%$ (best margin), respectively. The combined-only pattern therefore persists throughout each box below the first threshold of each pair. In Fig.~\ref{fig:rob}, the two benchmarks retained for finite-loop checks are shown; the high-mixing point is exceptionally sensitive to changes of the strengths. All six central strengths are positive. The thresholds are for rectangular uncertainties in the reconstructed strengths at fixed null spectrum; they neither describe mass-matrix deformations nor represent experimental precision or statistical coverage. Strict violation requires a half-width below the boundary.

\begin{figure}[htbp]\centering\includegraphics[width=.95\linewidth]{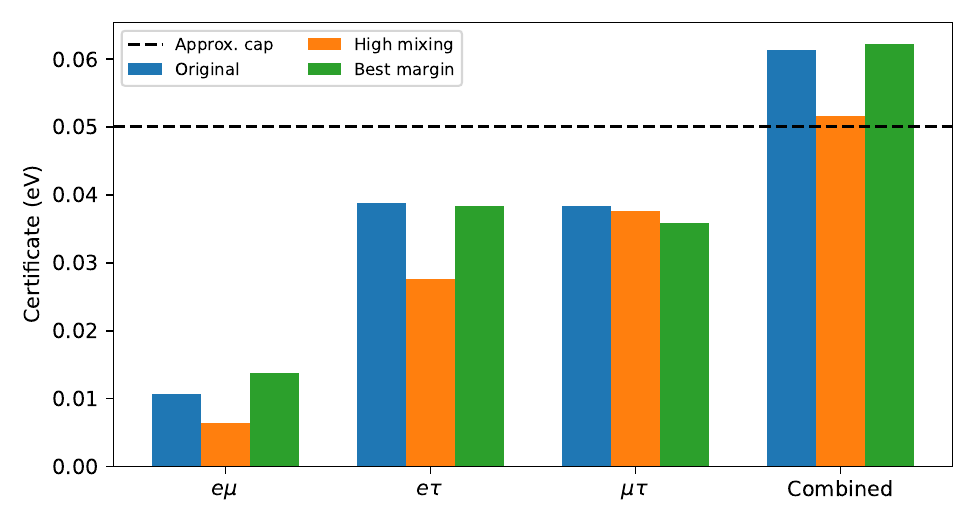}\caption{Tree-level certificates for the three four-singlet benchmarks in Table~\ref{tab:treebench}.}\label{fig:treebench}\end{figure}
\begin{figure}[htbp]\centering\includegraphics[width=.98\linewidth]{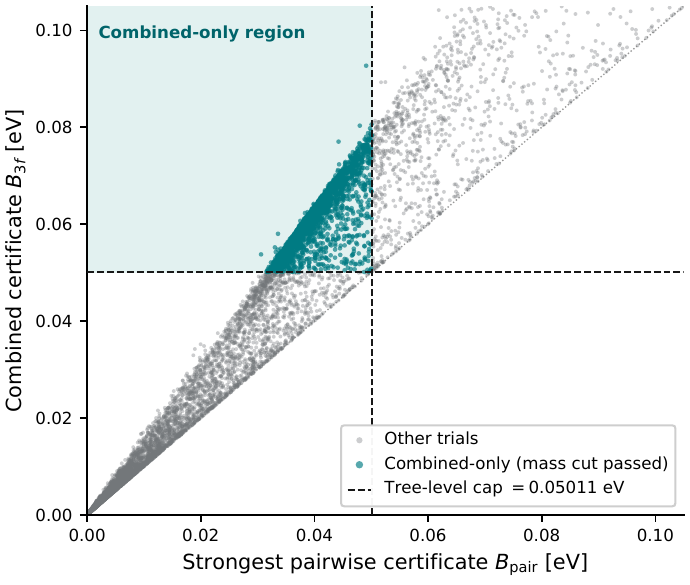}\caption{Local leading-order seesaw scan near the tree-level cap $0.05011$ eV (normal ordering, $m_1=0$). The shaded region satisfies $B_{\rm pair}<m_3$ and $B_{3f}>m_3+m_1$; coloured points pass these inequalities and the mass residual cut. Grey points denote other trials. The range contains 10643 of 12000 trials, including all 3261 accepted trials.}\label{fig:scan}\end{figure}

Figure~\ref{fig:treebench} compares the three exact benchmark certificates. Figure~\ref{fig:scan} displays the strongest pairwise and combined certificates of the local leading-order scan. All 3261 accepted trials are visible in the near-cap range; 1357 other trials lie outside the plotted axes. The full-range scatter and acceptance counts by perturbation scale are supplied in the numerical reproduction material.

\subsection{Numerical finite-loop checks}
Table~\ref{tab:finitechecks} compares the unretuned finite correction and the certificates after the fixed-block retuning described above. The original and best-margin points retain the combined-only pattern relative to the representative tree-level caps. Their unretuned correction norms are well below the largest light mass. In contrast, the unretuned high-mixing point has a correction of approximately 13.38 eV and its largest light mass in the fixed-block calculation is 13.42 eV; it is not used as a radiatively stable example.

A stronger-mixing four-singlet example can also be built with two independent quasi-degenerate pairs. For the same real $U_\nu$, put $v_j=i(U_\nu)_{:j}\sqrt{m_j}$ for $j=2,3$ and choose
\begin{equation}\label{eq:twopair}
\begin{split}
q=\big(&v_2\cosh y,\;iv_2\sinh y,\\
       &v_3\cosh y,\;iv_3\sinh y\big).
\end{split}
\end{equation}
Since $\cosh^2y-\sinh^2y=1$, the leading tree mass relation is preserved for any real $y$. For $y=6$ the total squared mixing after the fixed-block retuning is $2.75\times10^{-7}$, with approximately $7.06\times10^{-8}$ and $2.04\times10^{-7}$ in the two groups. Both tree-level bounds are violated, illustrating a larger violation margin rather than combined-only exclusion.

\begin{table}[htbp]
\caption{Finite-loop checks. $\epsilon_0$ is the norm of Eq.~\eqref{eq:loopblock} at the unretuned point. $\delta m=\max_j|m_j-m_j^{\rm target}|$ and the last two columns refer to the retuned fixed-block spectrum. All quantities are in eV. Dashes mark a point not used as a stable benchmark.}
\label{tab:finitechecks}
\begin{ruledtabular}
\small\setlength{\tabcolsep}{2pt}
\begin{tabular}{lrrrr}
Point & $\epsilon_0$ & $\delta m$ & $B_{\rm pair}$ & $B_{3f}$\\
\hline
Original & $3.83{\times}10^{-4}$ & $1.11{\times}10^{-11}$ & 0.038880 & 0.061370\\
Best margin & $2.76{\times}10^{-4}$ & $1.15{\times}10^{-11}$ & 0.038351 & 0.062308\\
High mixing & 13.38 & -- & -- & --\\
Two pairs & $5.51{\times}10^{-5}$ & $1.02{\times}10^{-8}$ & 121.690 & 126.077\\
\end{tabular}
\end{ruledtabular}
\end{table}

The correction norms of the retuned original, best-margin and two-pair examples are $3.84\times10^{-4}$, $2.76\times10^{-4}$ and $5.52\times10^{-5}$ eV, respectively. At fixed central strengths of the original and best-margin points and a representative null cap of $0.05011$ eV, the combined violation would persist if an independently justified constant-block norm budget under the at-most-three-singlet null were below approximately 5.63 and 6.10 meV, respectively, as follows from $B_{3f}>m_3+m_1+2\epsilon$. These numbers are tolerable correction budgets for the competing null, not estimates of its corrections obtained from the four-singlet points. Strength uncertainties and a larger allowed light mass can reduce them. Applying the same exact strength-box calculation to the retuned fixed-block central strengths, while retaining the common illustrative tree-level null cap, yields combined-only half-width boundaries of $2.9044\%$ and $3.4482\%$ for the original and best-margin constructions. These strength-uncertainty thresholds change if the allowed corrections or light spectrum increase the null cap.

\section{Experimental implications}\label{sec:experiment}
For collider context see Ref.~\cite{collider}. For on-shell $Z$ production at small mixing, the inclusive rate scales with $U_I^2=\sum_\alpha|S_{\alpha I}|^2$ and phase space $(1-M_I^2/m_Z^2)^2(1+M_I^2/(2m_Z^2))$. The mean path length is $\lambda_I=\beta\gamma\hbar c/\Gamma_I$ and the ideal window probability is $P_I=e^{-L_{\min}/\lambda_I}-e^{-L_{\max}/\lambda_I}$. Incoherent expected tagged counts are schematically
\begin{equation}\begin{split}\mu_{\alpha g}={}&N_Z\sum_{I\in\mathcal G_g}{\rm BR}(Z\to N_I\nu)\\ &\times {\rm BR}(N_I\to\ell_\alpha jj)P_I\eta_{\alpha I}+b_{\alpha g}.\end{split}\end{equation}
Extracting grouped strengths from these counts requires accounting for flavour-dependent efficiencies, migration, lifetime dependence and interference. For $k$ equal-mass, equal-mixing incoherent states with fixed flavour fractions in the long-lived limit, production and decay probability each scale as $U_I^2$. At fixed total mixing squared $U_{\rm tot}^2$, the accepted yield scales as $(U_{\rm tot}^2)^2/k$. Equal yield therefore requires total mixing squared larger by $\sqrt k$. This yield scaling holds only in the stated limit.

To estimate inclusive rates for the retuned benchmarks, the neutral-current coupling $C=L^\dagger L$, with $L=(K\;S)$ from the fixed-block spectrum, gives
\begin{equation}
\begin{split}
{\rm BR}(Z\to\nu N_I)\simeq{}&
\frac{2\, {\rm BR}_{\rm SM}(Z\to{\rm inv.})}{3}
\sum_{i=1}^3|C_{i,3+I}|^2\\
&\times(1-z_I)^2(1+z_I/2),
\end{split}
\end{equation}
where $z_I=M_I^2/m_Z^2$ and light masses are neglected in the phase space \cite{wang}. Taking $\mathrm{BR}_{\rm SM}(Z\to{\rm inv.})\simeq0.20$ gives an inclusive branching fraction summed over the four heavy states of $3.45\times10^{-8}$ for the retuned two-pair example. For $10^{12}$ produced $Z$ bosons this corresponds to $3.45\times10^4$ heavy neutrinos before selection. The reconstructed yield in displaced-vertex searches depends on the mass, lifetime, flavour composition and signal hypotheses \cite{atlasdv,cmsdv}; we do not calculate a direct-search likelihood or detector reach. For the same point, the full seven-state dipole sum with the loop function of Ref.~\cite{abada} and SM muon-width normalization gives $\mathrm{BR}(\mu\to e\gamma)\simeq5.16\times10^{-22}$, below the MEG II published limit $1.5\times10^{-13}$ at 90\% CL \cite{megii}. This single charged-lepton flavour-violation comparison is not a global constraint analysis.

For the combined-only benchmarks, the event rates are much smaller. The same prescription gives inclusive branching fractions of $3.42\times10^{-11}$ and $3.43\times10^{-11}$ for the retuned original and best-margin points, respectively. Either produces only about 34 heavy neutrinos per $10^{12}$ produced $Z$ bosons before selection. Even ideal counting statistics would not permit percent-level reconstruction of six flavour-group strengths in such a sample; branching fractions, displaced-decay acceptance, efficiencies, backgrounds and migration impose further restrictions.

The high-mixing tree-level point requires a relative interval half-width below $0.002218\%$ and has a large unretuned finite correction. The two-pair point gives a larger yield but violates both types of bound.
These examples establish the mathematical complementarity of the combined test, not the feasibility of the required measurements. A phenomenological sensitivity study would require radiatively controlled, larger-mixing configurations that exhibit combined-only violation, together with a validated detector model.
\section{Discussion and conclusions}
Starting from the exact seesaw mass-block identity, we derived phase-independent necessary conditions on the absolute mass-weighted flavour strengths of two disjoint groups.
For the canonical tree-level model with at most three singlets, the pairwise and combined bounds in Eqs.~\eqref{eq:pair-bound} and \eqref{eq:combined-bound} test different combinations of the measured strengths.
Four-singlet solutions show that the combined bound can be violated without violating any of the pairwise bounds.
The interval extrema and the contamination bound allow such a violation to be assessed in the presence of bounded reconstruction uncertainties.

The original and best-margin solutions retain this pattern after retuning with the finite active-block prescription, at the representative tree-level null cap.
The two-pair construction shows that larger mixing can produce a substantial violation of both bounds.
A multiplicity inference beyond tree level still needs an independently justified matching prescription and correction budget for the competing hypothesis, as well as the allowed light-neutrino spectrum.
The examples with combined-only violation have low inclusive production rates or stringent strength-precision requirements, as discussed in Sec.~\ref{sec:experiment}. A detector-level sensitivity analysis and a complete pole-level calculation remain outside the scope of this work.

The principal result is a test of restricted multiplicity using grouped flavour observables when individual members need not be resolved. Its advantage is relative to the separate pairwise bounds. Failure of a necessary condition excludes the assumed model, but satisfaction does not establish its viability.

\begin{acknowledgments}
The author gratefully acknowledges financial support from the Secretar\'ia de Ciencia, Humanidades, Tecnolog\'ia e Innovaci\'on (SECIHTI), Mexico, through a doctoral scholarship.
\end{acknowledgments}

\section*{AI Use Disclosure}
The research was conceived and directed by the author. ChatGPT (GPT-6.2 Sol) was used to assist with manuscript editing, literature assessment, mathematical exploration and cross-checking of derivations, and numerical analysis. Computational results were cross-checked through the mass-relation, diagonalization, reproducibility and independent numerical consistency tests described in the manuscript and its appendices.
The author takes full responsibility for the scientific content of this work.

\section*{Data Availability}
The numerical reproduction archive contains the benchmark inputs, mass matrices, scan data, validation routines, plotting scripts, and instructions for reproducing the numerical results. The archive is available from the author upon reasonable request.
\appendix

\section{Exact mass-block identity}

The Takagi factorization
\begin{equation}
    U^T\mathcal{M}U=D,
\end{equation}
and the unitarity of $U$ give
\begin{equation}
    \mathcal{M}=U^*DU^\dagger.
\end{equation}
Conjugation and restriction to the active-neutrino sector give
\begin{equation}
    \Delta_{LL}^*
    =
    KD_\ell K^T+SD_HS^T.
\end{equation}

The unitarity of the full mixing matrix implies
$KK^\dagger\leq I$, and consequently
\begin{equation}
    \|K\|_2\leq 1,
    \qquad
    \|K^T\|_2\leq 1.
\end{equation}
Using the singular-value inequality
\begin{equation}
    \sigma_j(ABC)
    \leq
    \|A\|_2\,\sigma_j(B)\,\|C\|_2,
\end{equation}
together with the additive singular-value perturbation
inequality, one obtains
\begin{equation}
    t_j\leq m_{4-j}+\epsilon,
\end{equation}
where $\epsilon$ denotes the assumed spectral-norm
bound on the effective active-sector mass correction.

No expansion in the active-heavy mixing is required.

\section{Singular-value bounds for restricted multiplicity}

\subsection{Two heavy neutrinos}

For two heavy-neutrino states, consider the reduced
singular-value decomposition
\begin{equation}
    Q=L\Sigma W^\dagger,
\end{equation}
where $L^\dagger L=I_2$, $W$ is unitary, and
\begin{equation}
    \Sigma=\operatorname{diag}(s_1,s_2).
\end{equation}

Consequently,
\begin{equation}
    QQ^T=L\Sigma C\Sigma L^T,
\end{equation}
with
\begin{equation}
    C=W^\dagger W^*.
\end{equation}
The matrix $C$ is unitary. Multiplication by the
isometric factors $L$ and $L^T$ preserves the two
singular values of the intermediate matrix, including
possible zero singular values.

Since
\begin{equation}
    |\det(\Sigma C\Sigma)|
    =
    (s_1s_2)^2,
\end{equation}
the product of the corresponding singular values satisfies
\begin{equation}
    t_1t_2=(s_1s_2)^2.
\end{equation}

This identity remains valid in the rank-deficient limit.

\subsection{Three heavy neutrinos}

For three heavy-neutrino states, consider the square
singular-value decomposition and define the subspace
\begin{equation}
    E=\operatorname{span}(e_1,e_2).
\end{equation}

Since $C$ is unitary, the dimension formula gives
\begin{equation}
    \dim(E\cap C^{-1}E)\geq 2+2-3=1.
\end{equation}

A nonzero vector $y\in E\cap C^{-1}E$ therefore exists.
For $s_2>0$, choose $x\in E$ such that $\Sigma x=y$.
Because $Cy\in E$, one obtains
\begin{equation}
    \frac{\|\Sigma C\Sigma x\|}{\|x\|}
    \geq
    \frac{s_2\|Cy\|}{\|y\|/s_2}
    =
    s_2^2,
\end{equation}
where the unitarity of $C$ has been used.

It follows that
\begin{equation}
    t_1\geq s_2^2.
\end{equation}
For $s_2=0$, the inequality holds trivially.

Furthermore, the smallest singular value satisfies
\begin{equation}
    \|QQ^Tx\|
    \geq
    s_3\|Q^Tx\|
    \geq
    s_3^2\|x\|,
\end{equation}
which implies
\begin{equation}
    t_3\geq s_3^2.
\end{equation}

Zero padding extends these inequalities to configurations
containing fewer than three heavy-neutrino states.

\section{Bounds on grouped flavour observables}

\subsection{Pairwise flavour certificates}

Define the weighted mixing matrix
\begin{equation}
    A=Q\sqrt{P},
\end{equation}
where the weights vanish outside the selected groups.

For a given pair of charged-lepton flavours
$\alpha$ and $\beta$, the off-diagonal element of
the corresponding Gram matrix is
\begin{equation}
    z=
    \sum_g\sum_{I\in\mathcal{G}_g}
    A_{\alpha I}A_{\beta I}^*.
\end{equation}

Applying the Cauchy--Schwarz inequality separately
within each group, followed by the triangle inequality,
gives
\begin{equation}
    |z|
    \leq
    \sum_g R_{\alpha g}R_{\beta g}.
\end{equation}

At fixed diagonal entries, the smaller eigenvalue of a
two-dimensional Gram matrix is a nonincreasing function
of the magnitude of its off-diagonal element.

The preceding inequality therefore relates the pairwise
grouped-strength certificate to the corresponding
singular value of the underlying weighted mixing matrix.

Row selection and multiplication by $\sqrt{P}$ are contractions, giving the pairwise bound.

\subsection{Combined three-flavour certificate}

Consider the best rank-one approximation to $Q$,
\begin{equation}
    Q_1=s_1u_1v_1^\dagger.
\end{equation}

The grouped amplitude matrix associated with this
approximation is defined by
\begin{equation}
    R_{1,\alpha g}
    =
    \left\|
    (Q_1\sqrt{P})_{\alpha,\mathcal{G}_g}
    \right\|.
\end{equation}

This matrix factorizes into a flavour-dependent vector
$s_1|u_{1\alpha}|$ and a group-dependent vector determined
by the weighted norms of $v_1$. Consequently,
\begin{equation}
    \operatorname{rank}(R_1)\leq 1.
\end{equation}

Applying the reverse triangle inequality separately to
every flavour and group, together with the Frobenius-norm
rank-one approximation bound, gives
\begin{align}
    \sigma_2^2(R)
    &\leq
    \|R-R_1\|_F^2
    \notag\\
    &\leq
    \|(Q-Q_1)\sqrt{P}\|_F^2
    \notag\\
    &\leq
    \|Q-Q_1\|_F^2
    \notag\\
    &=s_2^2+s_3^2.
\end{align}

This gives the upper bound on the combined certificate in terms of the singular values of $Q$.

\subsection{Two-singlet product bound}

For two heavy-neutrino states distributed between two
nonempty disjoint groups, the grouped amplitude matrix
satisfies $R=|A|$, up to a column permutation.

Every two-row minor obeys
\begin{equation}
    \left||a||d|-|b||c|\right|
    \leq
    |ad-bc|,
\end{equation}
as a consequence of the reverse triangle inequality.

The Cauchy--Binet identity relates the sum of the squared
two-row minors to the determinant of the corresponding
two-column Gram matrix. Taking the square root establishes
the product bound stated in the main text.

If one of the groups is empty, the grouped amplitude
matrix has rank at most one and the product vanishes.

\section{Robustness under strength uncertainties}

\subsection{Exact minimization over independent intervals}

For a nonnegative matrix $R$, replacing a real unit
vector by one whose components have opposite signs
cannot increase the quantity $\|Rv\|^2$.

A minimizing vector may therefore be parametrized as
\begin{equation}
    v=
    \begin{pmatrix}
        \cos\theta\\
        -\sin\theta
    \end{pmatrix},
    \qquad
    0\leq\theta\leq\frac{\pi}{2},
\end{equation}
up to an overall sign.

For a fixed value of $\theta$, the contribution from
each flavour row ranges over the interval
$[d^-_\alpha,d^+_\alpha]$ defined in the main text.
Its minimum squared contribution is the squared
distance of this interval from zero.

Because the strength intervals are independent,
the individual row minima can be attained
simultaneously. Compactness of the allowed parameter
domain permits the interchange of the minimizations
over the amplitude matrix and the angular variable.

Between successive interval breakpoints, the resulting
objective is a quadratic trigonometric function whose
derivative takes the form
\begin{equation}
    (B-A)\sin 2\theta-2C\cos 2\theta.
\end{equation}

The exact global minimum is consequently obtained by
evaluating the stationary points and interval endpoints.
Constant pieces may be evaluated at any point within
the corresponding interval. The result is the exact minimum over the rectangular uncertainty region, without sampling.

\subsection{Additive contamination}

For nonnegative quantities $x$ and $d$,
\begin{equation}
    \left(\sqrt{x+d}-\sqrt{x}\right)^2
    \leq d.
\end{equation}

Summing this inequality over the flavour-group entries
bounds the Frobenius norm of the corresponding amplitude
perturbation. Since the spectral norm is bounded by the Frobenius norm,
the singular-value perturbation inequality then yields
the contamination-dependent certificate bound presented
in the main text.

\subsection{Pairwise maximum over the uncertainty region}
\label{app:pairmax}

Consider a strictly positive $2\times2$ matrix $A$
with $\det A\neq 0$. The larger singular value is simple because $A^TA$
has strictly positive off-diagonal elements. Its
associated left and right singular vectors may both
be chosen to have strictly positive components.

Their orthogonal complements can be oriented with
the sign pattern $(+,-)$. With these orientations,
the action of $A$ on the complementary right vector
is related to the complementary left vector through
a signed coefficient whose sign is determined by
$\operatorname{sign}(\det A)$.

For a simple positive singular value, the derivative
with respect to an individual matrix element is
\begin{equation}
    \frac{\partial\sigma_2}{\partial A_{ij}}
    =
    u_{2i}v_{2j},
\end{equation}
where the corresponding left and right singular
vectors are consistently oriented.

For $\det A>0$, the resulting derivative signs are
\begin{equation}
    \operatorname{sign}
    \left(
        \frac{\partial\sigma_2}{\partial A}
    \right)
    =
    \begin{pmatrix}
        + & -\\
        - & +
    \end{pmatrix}.
\end{equation}
The signs are reversed for $\det A<0$.

In the positive-determinant branch, increasing the
diagonal elements and decreasing the off-diagonal
elements cannot decrease either the determinant or
the smaller singular value. The extremum is therefore
attained at the corresponding checkerboard corner
$R_+$.

Similarly, in the negative-determinant branch,
decreasing the diagonal elements and increasing the
off-diagonal elements leads to the opposite
checkerboard corner $R_-$ without decreasing the
smaller singular value.

At zero determinant, the smaller singular value
vanishes. Nonnegative boundary matrices follow by
continuity from strictly positive intervals.

Since both checkerboard corners are feasible, the
maximum pairwise certificate is equal to the larger
of their corresponding certificate values.

Maximization over the three charged-lepton flavour
pairs establishes Eq.~\eqref{eq:pairboxmax}.

\section{Conditional extension to radiative corrections}

For a constant effective active-sector mass block,
the exact mass-block identity derived in Appendix A
remains directly applicable.

More generally, consider a light-neutrino mass
representation of the form
\begin{equation}
    m_\nu=-qWq^T+E,
\end{equation}
where $W$ is diagonal and the remainder satisfies
\begin{equation}
    \|E\|_2\leq\epsilon_{\rm rem}.
\end{equation}

Choosing a complex square root of each diagonal
element of $W$, define
\begin{equation}
    q_w=qW^{1/2}.
\end{equation}

It follows that
\begin{equation}
    q_wq_w^T=E-m_\nu.
\end{equation}

The additive singular-value perturbation inequality
therefore gives
\begin{equation}
    t_j\leq m_{4-j}+\epsilon_{\rm rem}.
\end{equation}

Suppose that the weights satisfy
\begin{equation}
    |w_I|\geq\omega_g>0,
    \qquad
    I\in\mathcal{G}_g.
\end{equation}

Within each observed group, introduce the effective
weights
\begin{equation}
    p'_I=
    \frac{p_I\omega_g}{|w_I|}
    \leq 1,
\end{equation}
with vanishing weights outside the selected groups.

The resulting grouped strengths are precisely
\begin{equation}
    X'_{\alpha g}=\omega_gX_{\alpha g},
\end{equation}
where $X_{\alpha g}$ denotes the grouped strengths
constructed from $q$.

Applying the results of Appendix C to $q_w$ establishes
the weighted certificate bounds without invoking an
entrywise monotonicity assumption for singular values.

The extension requires independently justified matching and a controlled remainder bound; it is not a pole-mass calculation.

\section{Numerical methodology and reproducibility}

\subsection{Generation of seesaw configurations}

Starting from an optimized four-singlet configuration,
we generate 1500 perturbations at each of eight scales
with pseudorandom seed 283, for a total of 12000 trials.

The perturbations are constructed using a complex
antisymmetric generator $\Omega$, satisfying
\begin{equation}
    \Omega^T=-\Omega.
\end{equation}

The corresponding complex orthogonal transformation
obeys
\begin{equation}
    e^\Omega\left(e^\Omega\right)^T=I.
\end{equation}

This construction preserves the leading-order
quadratic seesaw mass relation.

The parameter scan is performed using the leading-order
matrix $q$. A configuration is retained when the
combined-only certificate margin is strictly positive
and the Frobenius norm of the light-neutrino mass
residual satisfies
\begin{equation}
    r_m<10^{-8}\,\mathrm{eV}.
\end{equation}

The acceptance fraction is specific to the local scan and its sampling prescription; it is not a parameter-space probability or an experimental exclusion.

\subsection{High-precision Takagi diagonalization}

For the selected benchmark configurations, the full
symmetric neutrino mass matrix is reconstructed using
\begin{equation}
    m_D=q\sqrt{M_R},
\end{equation}
where $M_R$ is diagonal and positive.

Writing the complex symmetric mass matrix as
\begin{equation}
    \mathcal{M}=A+iB,
\end{equation}
the Takagi problem can be represented by the real
symmetric matrix
\begin{equation}
    \mathcal{H}=
    \begin{pmatrix}
        A & -B\\
        -B & -A
    \end{pmatrix}.
\end{equation}

This representation implements the Takagi equation
\begin{equation}
    \mathcal{M}u=mu^*,
    \qquad
    u=x+iy.
\end{equation}

The nonnegative eigenvalue branch and the corresponding
complex vectors determine the Takagi factorization,
with the null subspace treated consistently in the
rank-deficient limit.

High-precision diagonalization gives the light and heavy masses, active-heavy mixing elements and grouped certificates. We check the reconstruction and unitarity residuals and the exact active-sector mass-block identity.

\subsection{Verification of the flavour certificates}

The pairwise and combined certificates are evaluated
directly from the numerical grouped flavour strengths.

We compare equivalent Gram-matrix and singular-value formulations and use separate matrix-based stress tests to check the algebraic inequalities and grouped-strength extension in Eq.~\eqref{lowergroup}. Sensitivity to the lightest neutrino mass under the
restricted-multiplicity hypothesis is evaluated at
fixed reconstructed strengths by varying the
corresponding theoretical null cap.

This procedure does not generate new seesaw solutions
at different lightest-neutrino masses. The generic-matrix tests are algebraic checks, not physical fits.

\subsection{Finite radiative-correction analysis}

The finite radiative contribution is evaluated using
Eqs.~\eqref{eq:loopweight} and \eqref{eq:loopblock},
with the tree-level Takagi masses and mixing matrices of the selected configurations. The spectral evaluation is compared with the
corresponding leading-order expansion.

Following the prescribed column retuning of $q$, the resulting neutrino mass matrix is rediagonalized with the finite active-sector contribution held fixed. We compute the corrected light-neutrino masses, flavour-dependent active-heavy mixings, grouped certificates and inclusive production estimates, checking the Takagi reconstruction, unitarity and mass-block identity throughout.

The resulting spectra use the fixed active block and are not complete one-loop pole spectra. The additional larger-mixing two-pair construction is investigated separately and is not included in the sample of 12000 local seesaw configurations.

\subsection{Numerical robustness of the physical benchmarks}

We use the six nonzero grouped strengths obtained from exact tree-level diagonalization of each selected four-singlet benchmark.

Independent relative uncertainty intervals are
constructed around the numerical central values.
The minimum combined certificate is evaluated using
the piecewise angular minimization described above,
while the maximum pairwise certificate is determined
using Eq.~\eqref{eq:pairboxmax}.

Feasible minimizing matrices and bounded scalar minimization within the angular intervals provide independent checks of the extrema. Numerical root finding determines the boundary for combined-only violation throughout the box. The thresholds refer to rectangular strength uncertainties at a fixed null cap, not measured uncertainties, detector sensitivities or a global confidence region.

\subsection{Computational reproducibility}

The numerical reproduction archive contains the original benchmark inputs and mass matrices, scan data, numerical routines, plotting scripts and instructions for repeating the calculations and validation checks. It distinguishes algebraic illustrations and consistency tests from explicit seesaw configurations and inclusive production estimates. The numerical study is not a global experimental viability analysis.

\end{document}